\documentclass[conference]{IEEEtran}
\IEEEoverridecommandlockouts

\usepackage[T1]{fontenc}
\usepackage{amsmath,amssymb}
\usepackage{booktabs}
\usepackage{multirow}
\usepackage{array}
\newcolumntype{P}[1]{>{\raggedright\arraybackslash}p{#1}}
\usepackage{xcolor}
\usepackage{needspace}
\usepackage{tikz}
\usetikzlibrary{arrows.meta,positioning,calc,fit,shapes.geometric}
\usepackage{pgfplots}
\pgfplotsset{compat=1.17}
\usepackage[hyphens]{url}
\usepackage[hidelinks]{hyperref}
\usepackage{cite}
\usepackage{paralist}
\usepackage{array,booktabs}
\usepackage{pgfplots}
\pgfplotsset{compat=1.17}
\usepackage[ruled,vlined]{algorithm2e}
\usepackage{amsmath}
\usepackage{amssymb}
\usepackage{algpseudocode}
\usepackage{listings}
\usepackage{xcolor}
\SetKwSwitch{Switch}{Case}{Other}
  {switch}{do}{case}{otherwise}{end switch}

\SetKwInOut{Input}{Input}
\SetKwInOut{Output}{Output}

\newcommand{\msg}[1]{\textbf{\texttt{#1}}}          % TDISP request names
\newcommand{\st}[1]{\texttt{#1}}           % TDI states
\newcommand{\p}[1]{\path{#1}}                      % file paths / identifiers
\newcommand{\FA}{\textsc{false\_accept}}
\newcommand{\FR}{\textsc{false\_reject}}
\newcommand{\SM}{\textsc{state\_mismatch}}

\newcommand{\revcolor}{}
\newcommand{\rev}[1]{#1}

\begin{document}

\title{
Securing TEE-I/O Device Firmware through Lifecycle Conformance Checking}
% Bounded Conformance Checking of  TEE Device Interface Security Protocol Implementations}
% \title{Behavioral Equivalence Checking of  TEE Device Interface Security Protocol Responders}
% Split-State Responders: A Lockstep Oracle for\\Semantic Violations in TDISP Device Attestation

% \author{ Anonymous Author \\
% Anonymous Author \\
% Anonymous Institutions
% }

\author{ Abishek Thirunavukkarasu$^*$, Quinn Burke$^\dag$ and Aruna Jayasena$^*$ \\
$^\dag$University of Arizona, Tucson, AZ, USA
\\ $^*$University of Massachusetts Amherst, Amherst, MA, USA
}

\maketitle

% =====================================================================
\begin{abstract}
\revcolor
TEE-I/O admits PCIe devices, such as GPUs, into the trust boundary of a confidential virtual machine, and admission rests on device firmware correctly enforcing the TDISP lifecycle. The TDISP specification defines this lifecycle but not where in the firmware its state and decisions should reside. In this paper, we show how this ambiguity can, and in practice does, lead to security vulnerabilities in the TDISP lifecycle. We first observe that public TDISP implementations split lifecycle state and decisions across two firmware layers: a shared protocol core and a device-specific, often proprietary, layer. Building on this, we develop a formal model of the TDISP lifecycle and a tool that drives request sequences through both the model and unmodified firmware. Applying it to three public open-source implementations, we show that splitting state and decisions can lead a device to accept requests the lifecycle forbids, so that a VM admits a device on false evidence (a false accept). We find 8 false accepts across these implementations among 1.1 million request sequences, none detected by their existing tests. We conclude that splitting is not only insecure but unnecessary: the lifecycle depends on nothing specific to the hardware, so it can be kept entirely in the shared protocol core. More broadly, attestation tells a VM which firmware a device runs, but not whether that firmware enforces the lifecycle correctly; our tool enables vendors, certifiers, and platform operators to check whether device firmware enforces the lifecycle correctly.
\end{abstract}

\begin{IEEEkeywords}
TDISP, SPDM, TEE-I/O, device attestation, bounded conformance checking, formal reference models
\end{IEEEkeywords}

\section{Introduction}

\begingroup\revcolor

Confidential computing has extended beyond the CPU. TEE-I/O architectures such as Intel TDX Connect~\cite{intel2023intel} and AMD SEV-TIO~\cite{devices2023amd} permit a confidential virtual machine to admit a Peripheral Component Interconnect Express (PCIe) device interface into its trust boundary, so that the device can read and write virtual machine (VM) memory directly. This is how GPUs and other accelerators can be brought into confidential AI workloads~\cite{nvidia-attestation}. A physical device may be divided into several such interfaces (e.g., PCIe virtual functions), each assigned to a different VM and served by the same firmware.

Admission rests on a lifecycle that the device firmware enforces for each interface (Figure~\ref{fig:intro}). At runtime, the host requests that the interface be locked, which freezes its configuration. The VM obtains a report of that configuration and verifies it. The host then requests that the interface be started, after which it may access VM memory, and a stop returns it to the unlocked state. SPDM authenticates the device beforehand~\cite{dsp0274}, and TDISP carries the lifecycle requests~\cite{pcisig-cma-tdisp}. Note that the host cannot observe the state of the device; it learns that state only from replies. Thus, if the device returns success where the lifecycle requires an error (e.g., it starts an interface that was never locked, or serves a report that no longer describes the interface), the VM admits the device on false evidence. We call such a reply a \emph{false accept}. It produces no crash and no malformed message, so the host cannot distinguish it from a correct reply.

\begin{figure}
    \centering
    \small
    \input{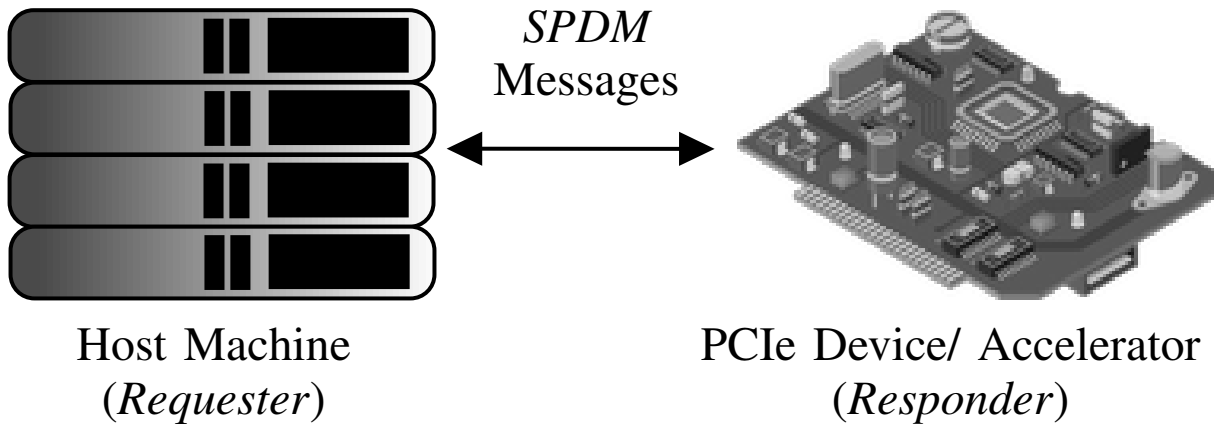}
    \vspace{-0.1in}
    \caption{Peripheral device attestation overview.}
    \label{fig:intro}
    \vspace{-0.2in}
\end{figure}

The TDISP specification defines this lifecycle, but not where in the device firmware its state and decisions should reside. Firmware that implements TDISP is typically divided into two layers: a shared protocol core, which parses each request and is the same for every device, and device-specific code, which performs the work on the hardware and is often proprietary. We observe that public TDISP implementations split lifecycle state and decisions across these two layers. This leaves room for ambiguity about which layer is responsible, for inconsistency across devices, and for security flaws that, in TEE-I/O, are silent and may cross the boundary between VMs that share a device.

Prior work on TEE-I/O has so far specified the host side of device admission~\cite{intel2023intel,naveh2024device}, and formal analysis of SPDM has established the security of the authentication handshake~\cite{cremers2023formal}. However, these works assume that an attested device enforces the lifecycle correctly. Existing tools are also not designed to detect a false accept: fuzzers typically rely on crashes~\cite{aflnet,sgfuzz}, and state-machine learning on TLS, DTLS, and EDHOC relies on manual inspection of a single session~\cite{deruiter-tls,dtls-statefuzz,edhocfuzzer}. What is needed is a means of checking device firmware against the lifecycle after every request, and an understanding of where its state and decisions should reside.

In this paper, we show how the ambiguity about where lifecycle state and decisions reside can, and in practice does, lead to security vulnerabilities. We develop a formal model of the TDISP lifecycle, derived from public TDISP documentation, and a tool that drives request sequences through both the model and unmodified firmware and compares their replies after every request. We apply it to three public implementations, Caliptra MCU firmware~\cite{caliptra-mcu-sw}, DMTF spdm-emu~\cite{dmtf-spdm-emu}, and spdm-rs~\cite{spdm-rs}, with Caliptra as the running example.

We find all three consequences. The implementations disagree on which layer checks which rule, and none clearly assigns the decision to either layer. More seriously, the split can lead a device to accept requests the lifecycle forbids. Where decisions are left to device-specific code, a request on one interface can change the state of another. Note that the device-specific code we examine is the sample that each project ships, which vendors may replace with their own. Where decisions are divided between the two layers, an authorization issued before a stop is still accepted after it. In total, we find 8 false accepts, none detected by existing tests.

Our analysis further reveals that splitting is not only insecure but unnecessary: every lifecycle decision depends only on protocol state, never on the hardware. The lifecycle can therefore be kept entirely in the shared protocol core. This removes the conditions behind the failures we observe and lets the lifecycle live in open code that anyone can inspect, while vendors keep their proprietary hardware work private. More broadly, attestation tells a VM which firmware a device runs, but not whether that firmware enforces the lifecycle correctly. Our tool enables vendors, certifiers, and platform operators to check whether device firmware enforces the lifecycle correctly, using only its replies.

In summary, this paper makes the following contributions:
\begin{compactitem}
\item We develop a formal model of the TDISP lifecycle and a tool that checks unmodified device firmware against it after every request, using only its replies (Section~\ref{sec:verif}).
\item We show, on three public TDISP implementations, that splitting lifecycle state and decisions between the protocol core and device-specific code leads to false accepts that no existing test detects (Section~\ref{sec:experiments}).
\item We show through analysis of the TDISP documentation that the split is unnecessary, since every lifecycle decision depends only on protocol state, and that keeping the lifecycle in the protocol core removes the conditions for these failures (Sections~\ref{sec:design} and~\ref{sec:centralize}).
\end{compactitem}

\endgroup

\section{Background and Related Work}
\label{sec:background}

% In this section, we first discuss the device attestation lifecycle using SPDM and TDISP in general. Next, we discuss the current ecosystem landscape.  Finally, we survey related work in terms of verifying device attestation protocols.
% \color{red}
We first discuss the device attestation lifecycle using SPDM and TDISP, followed by a survey of related work.
% \color{black}

\subsection{SPDM, TDISP, and the TDI Lifecycle}

\begin{figure}[ht]
    \centering
    \small
    \input{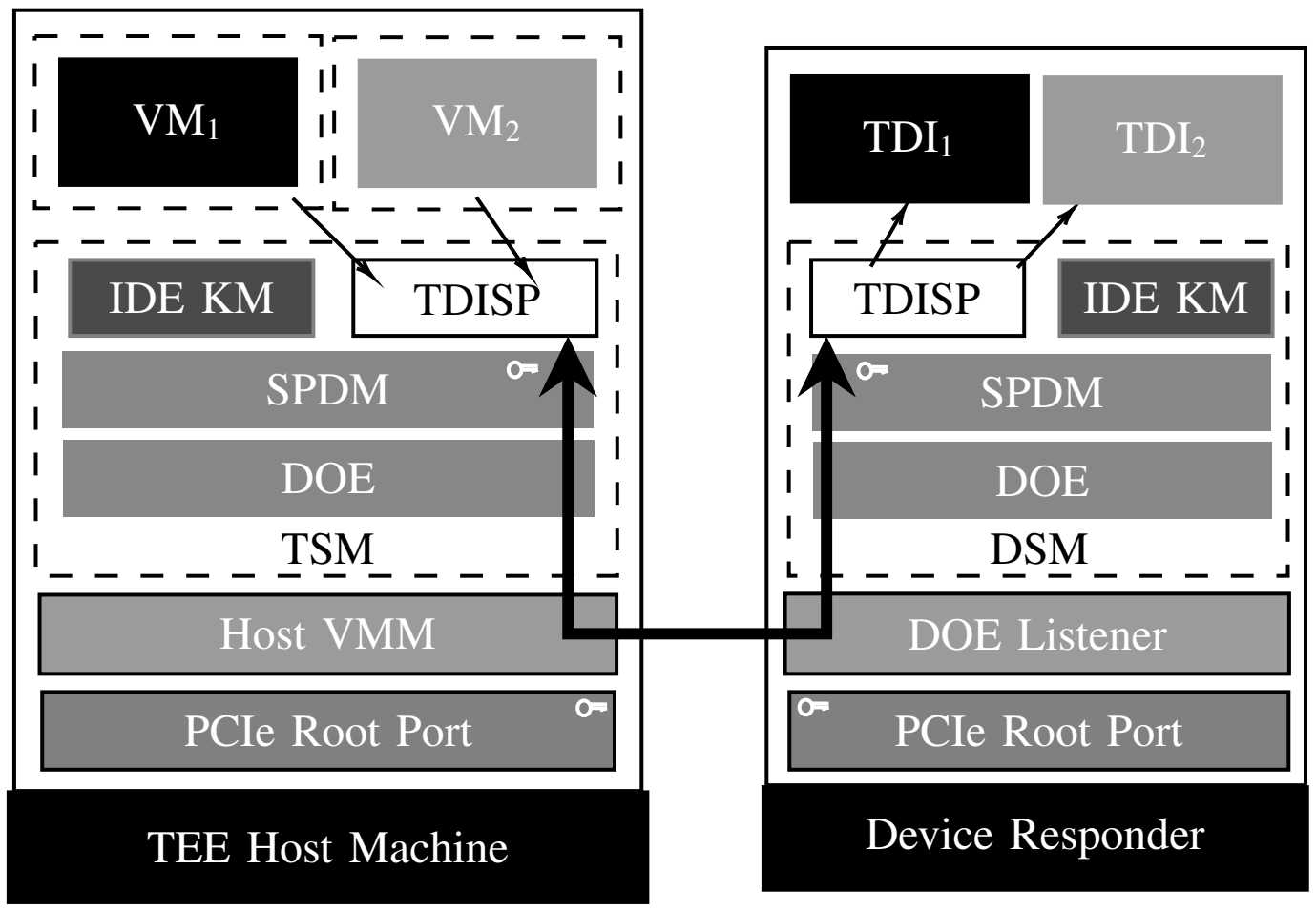}
    \vspace{-0.2in}
    \caption{Generalized device-attestation flow between confidential VMs and trusted device interfaces (TDIs). The trusted I/O host contains VMs that request access to protected devices, while the trusted I/O device exposes TDIs associated with those devices. A secure device-management channel carries attestation and key-management messages across the host–device boundary, allowing the participating components to establish trust before protected communication is enabled. The host and device management layers operate above the platform’s secure device-management and hardware-isolation mechanisms.}
    \label{fig:tdisp_attestation}
\end{figure}

SPDM~\cite{dsp0274} provides a common way to check the identity and security state of a device. A requester can obtain the device certificate chain, retrieve device measurements, and establish a protected session~\cite{dsp0277}. This process helps the requester decide whether the device is trusted before it sends protected data. After the session is established, a device-interface management protocol can use the protected channel to control access to a trusted device interface (TDI)\rev{, which we refer to as an interface}. The protocol can carry messages through a standard transport, such as PCIe DOE or MCTP. The transport carries the messages but does not decide whether the TDI is trusted or available.
As shown in Figure~\ref{fig:tdisp_attestation}, the TDI lifecycle includes several basic steps. First, a \rev{confidential VM} requests use of a TDI. The system then checks the identity and security state of the device. If the checks succeed, the system creates and configures the TDI, assigns it to the \rev{VM}, and allows protected communication. During use, the system records the TDI state and controls changes to its configuration. When the \rev{VM} no longer needs the TDI, the system removes the assignment and returns the interface to a safe state.

The \rev{TEE security manager (TSM) on the host} tracks these state changes. The \rev{hypervisor} may carry messages between the \rev{TSM} and the device, but it must not change the protected content or bypass the security checks. This separation allows the same general process to support different trusted execution environments, device types, and system designs. In the figure, the secure management path connects the \rev{VMs} on the host to the device interfaces on the trusted device. The path supports attestation, interface setup, protected use, and interface release.

\subsection{SPDM and TDISP implementation ecosystem.}

\rev{TDISP is supported by Intel TDX Connect and AMD SEV-TIO on the host side~\cite{intel2023intel,devices2023amd}, and NVIDIA documents its use for protected communication between confidential VMs and recent GPUs~\cite{nvidia-attestation}. Public device-side implementations include DMTF libspdm and spdm-emu~\cite{dmtf-libspdm,dmtf-spdm-emu}, the Rust-based spdm-rs~\cite{spdm-rs}, and the open-source Caliptra MCU firmware~\cite{caliptra-mcu-sw}.}

\rev{We refer to the device firmware that answers TDISP requests as the \emph{responder}. In each public implementation, the responder consists of a \emph{protocol core}, which parses each request and is the same for every device, and \emph{device-specific code}, which the core invokes through callbacks to perform the work on the hardware (i.e., the \texttt{TdispDriver} trait in Caliptra, the device library in DMTF spdm-emu, and the registered device callbacks in spdm-rs). Each project ships its device-specific code as a sample, which a vendor may replace with an implementation for its own hardware.}

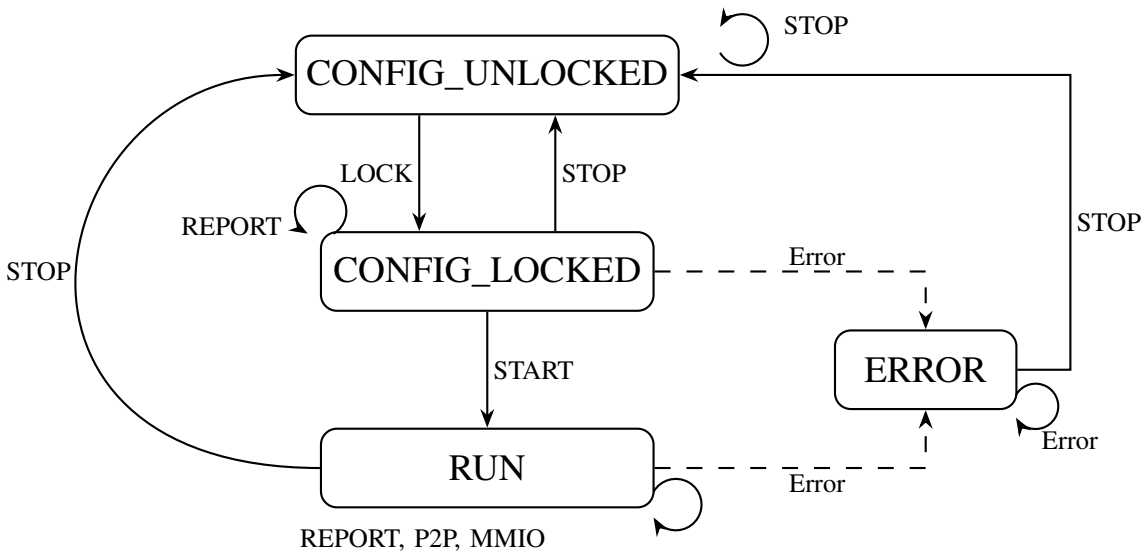
\begin{figure}[h]
\centering
\begin{tikzpicture}[
  state/.style={draw, rounded corners=3pt, minimum height=0.52cm, minimum width=2.2cm, inner sep=2pt, font=\scriptsize},
  lab/.style={font=\tiny, align=center, inner sep=1pt},
  >={Stealth[length=3.5pt]}]
\node[state] (U) at (0,0) {CONFIG\_UNLOCKED};
\node[state] (L) at (0,-1.3) {CONFIG\_LOCKED};
\node[state] (R) at (0,-2.6) {RUN};
\node[state, minimum width=1.2cm] (E) at (2.9,-1.95) {ERROR};
% lifecycle edges
\draw[->] ($(U.south)+(-0.45,0)$) -- node[lab, left] {LOCK} ($(L.north)+(-0.45,0)$);
\draw[->] ($(L.north)+(0.45,0)$) -- node[lab, right] {STOP} ($(U.south)+(0.45,0)$);
\draw[->] (L.south) -- node[lab, right] {START} (R.north);
\draw[->] (R.west) .. controls +(-2.39,0) and +(-1.67,0) .. node[lab, left, pos=0.5] {STOP} (U.west);
\draw[->, dashed] (L.east) -| node[lab, above, pos=0.3] {Error} (E.north);
\draw[->, dashed] (R.east) -| node[lab, below, pos=0.3] {Error} (E.south);
\draw[->] (E.east) -- ++(0.35,0) |- node[lab, right, pos=0.25] {STOP} (U.east);
% self-loops (labels as in Fig. 3-2)
\draw[->] ($(U.north)+(1.54,-0.12)$) arc[start angle=-150, end angle=150, radius=0.17];
\node[lab, anchor=west] at ($(U.north)+(1.92,0.06)$) {STOP};
\draw[->] ($(L.west)+(0.09,0.25)$) arc[start angle=-60, end angle=240, radius=0.17];
\node[lab, anchor=east] at ($(L.west)+(-0.21,0.30)$) {REPORT};
\draw[->] ($(R.south)+(1.10,0.11)$) arc[start angle=150, end angle=-150, radius=0.17];
\node[lab, anchor=west] at ($(R.south)+(-1.28,-0.21)$) {REPORT,  P2P, MMIO};
\draw[->] ($(E.south east)+(-0.01,0.1)$) arc[start angle=150, end angle=-150, radius=0.15];
\node[lab, anchor=west] at ($(E.south east)+(0.12,-0.2)$) {Error};
\end{tikzpicture}
\vspace{-0.1in}
\caption{Simplified per-TDI lifecycle used by the reference model. A \msg{START} transition additionally requires the applicable interface-specific nonce and authorization conditions. An error in \st{CONFIG\_LOCKED} or \st{RUN} moves the interface to \st{ERROR}; \msg{STOP} recovers the interface to \st{CONFIG\_UNLOCKED}.} \label{fig:fsm}
\vspace{-0.1in}
\end{figure}

Fig.~\ref{fig:fsm} shows a simplified per-TDI lifecycle derived from the Intel TEE-IO Specification~\cite{intel352723}. An interface begins in \st{CONFIG\_UNLOCKED}, where its configuration may be changed. A \msg{LOCK} operation moves the interface to \st{CONFIG\_LOCKED}, where the configuration is protected and the interface may provide a report. A permitted \msg{START} operation moves the interface to \st{RUN}; in the model, this transition also requires the applicable interface-specific nonce and authorization conditions. While running, the interface may provide reports and support approved P2P and MMIO operations. A \msg{STOP} operation returns an interface from either \st{CONFIG\_LOCKED} or \st{RUN} to \st{CONFIG\_UNLOCKED}. Errors during the locked or running states move the interface to \st{ERROR}, where it remains until \msg{STOP} returns it to \st{CONFIG\_UNLOCKED}. The self-loops denote operations that preserve the lifecycle state, including \msg{REPORT} in \st{CONFIG\_LOCKED} and \msg{REPORT}, \msg{P2P}, and \msg{MMIO} in \st{RUN}. The model represents the specified error and recovery transitions for the requests within its modeled alphabet; unsupported requests and unmodeled protocol features are excluded from its conformance claims.

\subsection{Related work}

There are promising approaches for verifying implementations and finding bugs in protocol oriented systems~\cite{jayasena2024directed}.Fuzzing~\cite{sgfuzz,aflnet,kitagawa2010aspfuzz,aflnet5,seqfuzzer, song2019spfuzz, jayasena2025fuss}, Equivalence Checking~\cite{jayasena2024hive, jayasena2025firmwall}, and Concolic Testing~\cite{witharana2024incremental, liu2024co3} are among the popular techniques in the literature. 

\vspace{0.05in}
\noindent\textit{\underline{\textbf{SPDM and TDISP analysis:}}} As we discussed, SPDM supports device authentication, measurement, and secure sessions, while TDISP manages the lifecycle of TDIs. Formal analysis of SPDM establishes security properties of the handshake and secured-session specification ~\cite{cremers2023formal}, but does not examine responder implementations or model the TDISP lifecycle. Existing implementation testing emphasizes message parsing, protocol exchanges, and legal conformance flows. It does not verify whether device firmware maintains lifecycle state independently for each TDI or whether \rev{a vendor's device-specific code} correctly rejects a request in an illegal state. \rev{The community thus lacks a means of checking whether device firmware enforces the TDISP lifecycle correctly.}

\vspace{0.05in}
\noindent\textit{\underline{\textbf{Protocol fuzzing and state-machine analysis:}}} Existing stateful fuzzers explore message sequences using crashes, coverage, or response-derived state as feedback. AspFuzz \cite{kitagawa2010aspfuzz},SPFuzz \cite{song2019spfuzz}, AFLNet \cite{aflnet,aflnet5}, SGFuzz
\cite{sgfuzz}, and ZFuzzer \cite{zfuzzer} target stateful protocols; SeqFuzzer \cite{seqfuzzer} and ChatAFL \cite{chatafl} improve generation of valid inputs. State-learning approaches infer implementation state machines for TLS, DTLS, and EDHOC~\cite{deruiter-tls,dtls-statefuzz,edhocfuzzer}, while DY fuzzing preserves cryptographic meaning during mutation~\cite{dyfuzzing}.

These approaches can reach deep protocol paths, but they cannot identify the failure central to TDISP: a \emph{false accept}. Here, a responder returns a well-formed success for a valid request even though the addressed interface is in a state where the lifecycle requires rejection. This outcome need not crash, reduce coverage, or produce malformed output. Further, learning one implementation's state machine does not establish that its behavior satisfies the documented TDISP lifecycle.

\vspace{0.05in}
\noindent\textit{\underline{\textbf{Equivalence checking and concolic testing:}}} Equivalence checking and hardware--firmware co-verification compare artifacts under a defined correspondence~\cite{jayasena2024hive}. Concolic and symbolic methods can reach difficult paths in firmware and hardware designs~\cite{jayasena2025firmwall,witharana2024incremental, liu2024co3}. Both are valuable when correctness is defined by an available reference artifact or implementation assertion.

\vspace{0.05in}
\noindent\textit{\underline{\textbf{Limitations of State-of-the-art:}}}
\rev{These approaches do not address the problem studied here. Fuzzing cannot label a well-formed success as wrong, learned state machines are inspected manually and cover a single session rather than state kept for each interface, and equivalence checking and concolic execution require a reference implementation or assertion that TDISP implementations do not provide. Moreover, none of them asks where in device firmware lifecycle state and decisions should reside.}

\section{Threat Model}
\label{sec:threat}

% \color{red}
We divide the TDISP lifecycle enforcement threat model into the system, trust, and adversary assumptions.
% \color{black}

\vspace{0.05in}
\begingroup\revcolor
\noindent\textit{\underline{\textbf{System model:}}}
We consider a confidential-computing platform on which a host assigns interfaces of a physical device to confidential VMs. A device may expose several interfaces, each assigned to at most one VM at a time and all served by the same device firmware (the responder)~\cite[p.~20]{intel352723}. The device firmware is typically divided into a protocol core, which is the same for every device, and device-specific code, which performs the work on the hardware. On the host, the TEE security manager (TSM) issues lifecycle requests on behalf of the platform and the VM, and the hypervisor carries every message between the host and the device~\cite[pp.~12,~19]{intel352723}.

\vspace{0.05in}
\noindent\textit{\underline{\textbf{Trust model:}}}
We trust the TSM, the root of trust of the device, the cryptographic primitives, and the secured SPDM session that carries TDISP messages. We do not trust the device firmware to enforce the lifecycle, and we make no assumption about where in the firmware the lifecycle is enforced.

\vspace{0.05in}
\noindent\textit{\underline{\textbf{Adversary:}}}
In our setting, we assume an untrusted hypervisor and a malicious co-tenant VM, as is standard in confidential computing~\cite{amd2020sevsnp,baumann2014haven,burke2024securing}. The adversary seeks to cause a false accept on an interface it does not own (e.g., to start, or to obtain a report for, an interface assigned to another VM). The hypervisor may relay, delay, reorder, repeat, or suppress messages, and may request any lifecycle operation the platform allows it to request (e.g., lock and stop for any interface)~\cite[pp.~20--21]{intel352723}. A co-tenant VM may issue valid requests for its own interface at any time. Note that the device cannot distinguish a request the TSM intended from one the hypervisor reordered or repeated, since it observes only a sequence of well-formed requests. Neither adversary can forge messages inside the secured session, recover session keys, or compromise the TSM or the root of trust of the device. Cryptographic attacks, physical attacks, fault injection, and hardware side channels are outside scope.
\endgroup

% Previous threat model (2026-11-14), kept for reference:

% We consider a confidential-computing platform in which a host assigns one or more TDIs of a physical device to protected workloads. A device may expose multiple TDIs, which share a device-resident TDISP responder but have independent lifecycle states. A trusted host-side manager coordinates interface assignment, while the device-side responder processes TDISP requests and enforces the lifecycle of each addressed TDI.

% \vspace{0.05in}
% \noindent\textit{\underline{\textbf{Adversary:}}}
% We consider an untrusted host software layer and a potentially malicious co-tenant workload. The untrusted host may relay, delay, reorder, repeat, or suppress requests that it is permitted to send through the platform. A co-tenant may issue valid requests for its assigned interface and attempt to affect another interface served by the same device responder. The adversary cannot forge authenticated SPDM messages, compromise the trusted host manager or device root of trust.

% \vspace{0.05in}
% \noindent\textit{\underline{\textbf{Trust and scope:}}}
% We assume correct cryptographic primitives, trusted platform components, and well-formed protocol messages. 
% Our goal is to determine whether the device responder maintains and enforces the required lifecycle separately for each TDI despite request reordering, repetition, and interleaving across interfaces. We do not consider cryptographic attacks, fault injection, or hardware side channels.

% \color{red}

\section{\rev{TDISP Lifecycle Requirements}}
\label{sec:design}

\rev{In this section, we derive the TDISP responder lifecycle requirements, their target security properties, and the inputs behind each lifecycle decision. These requirements form the reference model in Section~\ref{sec:verif}.}

\subsection{Lifecycle Requirements}

First, we derive a requirements ledger from the public TDISP specifications and the platform profile applicable to each evaluated responder. Based on this analysis, we identify three kinds of rules:

\begin{compactitem}
    \item \emph{Normative rules} are directly required by mandatory specification language. A violation of such a rule is reported as a protocol conformance violation.

    \item \emph{Profile rules} select behavior left open by the base specification, including authorization values, resource bounds, or optional lifecycle behavior. A difference should be reported when the DUT claims or is configured for the corresponding profile.

    \item \emph{Experimental hypotheses} capture behavior that is not mandated by the specification and is not selected by a declared profile. These hypotheses guide exploration but are reported only as implementation observations.
\end{compactitem}

In this analysis we isolate the implementation behavior from the security requirements. For example, a nonce returned by the DUT may be used to form a later well-formed request, but it does not determine whether accepting that request is correct. When public requirements are ambiguous or unavailable, we either preserve all outcomes consistent with the normative text or exclude the affected behavior from conformance claims. % Thus, implementation-derived assumptions about nonce reuse, resource reuse, or state neutrality cannot independently establish a protocol violation.

\subsection{Security Properties of Lifecycle Enforcement}

Once we identify the lifecycle requirements, we derived high-level security properties of a correctly
enforced lifecycle:

\begin{compactitem}
    \item \emph{P1: Evidence integrity.} State and report observations for an interface correspond to the configuration protected by that interface's current lifecycle.

    \item \emph{P2: Access gating.} An interface reaches \st{RUN} only through a lifecycle path and authorization conditions permitted by the applicable specification and profile.

    \item \emph{P3: Inter-interface isolation.} A request addressed to one interface does not alter the lifecycle state, authorization metadata, or evidence of another interface, except where the specification explicitly permits a device-global effect.

    \item \emph{P4: Availability and recoverability.} Required requests remain available in their specified states, specified recovery transitions are honored, and resources are reusable when required by the applicable profile.
\end{compactitem}

P1 and P2 are device-side prerequisites for trustworthy interface admission. A violation may invalidate the evidence or lifecycle assumptions used by the host, but it does not by itself demonstrate unauthorized access to confidential-VM memory. 
% We make an end-to-end security claim only when the corresponding trace is independently shown to be reachable through the deployed transport, secured-session, host-policy, authorization, and ownership layers.

\begingroup\revcolor
\subsection{Inputs to Each Lifecycle Decision}
\label{sec:inputs}

For each request, the responder decides whether the lifecycle permits it and, if so, what the new state of the addressed interface is. Table~\ref{tab:rules} lists the rule families that govern this decision and, for each, the information it reads. Every input is protocol state: the lifecycle state of an interface, the authorization metadata bound at its most recent \msg{LOCK} (e.g., a start nonce, where the platform profile requires one), whether its report is current, or the set of interfaces in use. No rule reads a hardware register or any other device-specific value. The one device-specific input is an event the device itself raises, such as a fault that moves a locked or running interface to \st{ERROR}; the device reports the event, but the resulting transition is again a protocol rule. Only the work that follows a decision (e.g., freezing a configuration, producing a report, enabling access to memory) depends on the hardware.

\begin{table}[t]
\revcolor
\vspace{-0.1in}
\caption{Lifecycle rule families and the inputs each reads. Exact applicability and permitted outcomes are defined by the requirements ledger.}
\label{tab:rules}
\centering
\footnotesize
\setlength{\tabcolsep}{3pt}
\begin{tabular}{@{}c P{3.7cm} P{2.5cm} c@{}}
\toprule
Rule & Requirement family & Inputs & Prop. \\
\midrule
R1 & Permitted source states and outcomes for \msg{LOCK}. & Lifecycle state & P1, P2 \\
R2 & Permitted source states, authorization conditions, and outcomes for \msg{START}. & Lifecycle state, authorization metadata & P2 \\
R3 & Binding and invalidation of profile-defined authorization metadata, when required. & Authorization metadata, lifecycle state & P1, P2 \\
R4 & Permitted \msg{STOP} transitions, metadata invalidation, and recovery. & Lifecycle state & P2, P4 \\
R5 & States and conditions in which a report is available and valid. & Lifecycle state, report validity & P1 \\
R6 & Per-interface scope of lifecycle state, authorization metadata, and evidence. & Interface identifier & P3 \\
R7 & Behavior for requests with no normal transition, including whether state is preserved or enters \st{ERROR}. & Lifecycle state & P1--P4 \\
R8 & Entry to, behavior within, and recovery from \st{ERROR}. & Lifecycle state, device-raised fault & P1--P4 \\
R9 & Device-global operations and their effects on existing interface lifecycles. & Lifecycle state of all interfaces & P3, P4 \\
R10 & Profile-defined resource allocation, release, and reuse. & Interfaces in use & P4 \\
\bottomrule
\end{tabular}
\vspace{-0.2in}
\end{table}
\endgroup

\color{black}

\section{\rev{Checking Lifecycle Enforcement}}
\label{sec:verif}

\rev{To determine whether device firmware enforces the lifecycle correctly, we check it against a reference model built from the requirements of Section~\ref{sec:design}. Our approach consists of three components: (1) an executable reference model that captures every behavior those requirements permit; (2) a semantic trace generator that constructs well-formed, stateful, cross-interface request sequences; and (3) a lockstep harness that runs each sequence against both the model and the unmodified firmware, compares their replies after every request, and reports the shortest sequence that exposes a divergence.}

\begin{figure*}[t]
\centering
\small
\input{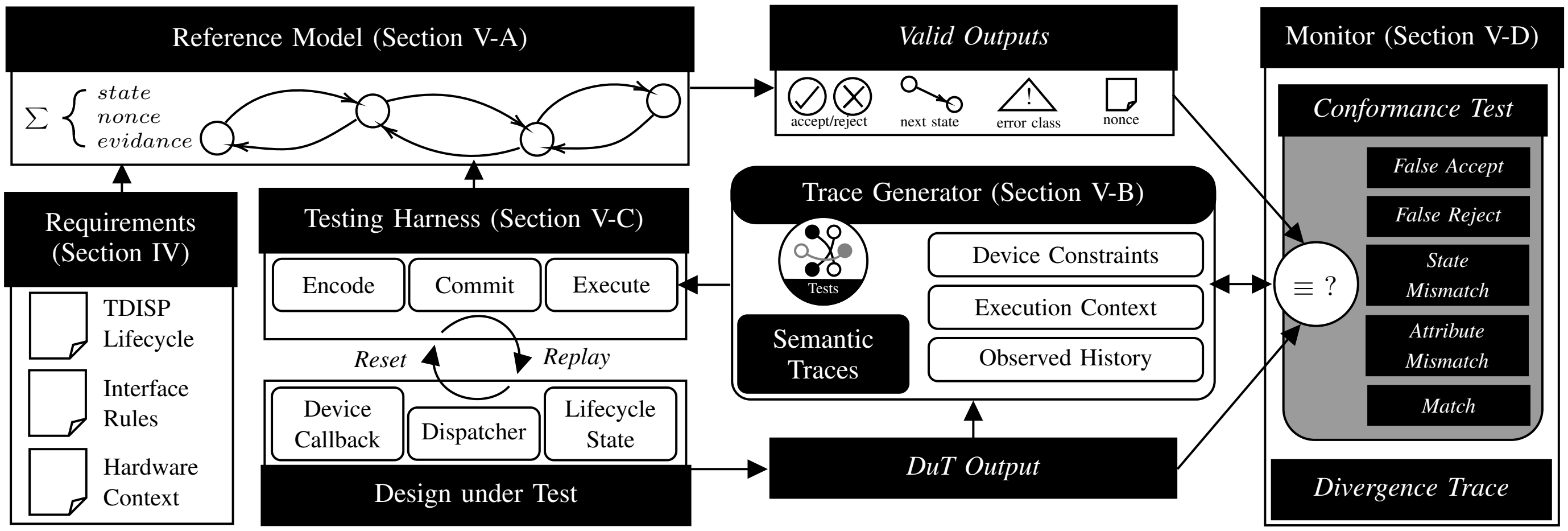}
\vspace{-0.2in}
\caption{Bounded model-based conformance checking. A trace generator selects field-valid lifecycle requests and executes each request against both the unmodified responder and a specification-derived, set-valued reference model. The harness and the monitor normalize the responder observation, update the set of reference states consistent with the preceding trace, and report a divergence when no specification- and profile-permitted outcome matches the observed acceptance, lifecycle state, or constrained response attributes.}
\label{fig:equivalence}
\vspace{-0.1in}
\end{figure*}

\subsection{Set-Valued Reference Model}
\label{sec:model}

This section details how we build the formal model from the identified requirements and security properties. \rev{Because the model encodes the rules of Table~\ref{tab:rules}, it decides every request using only protocol state, with no device-specific input.}

\vspace{0.05in}
\noindent\textit{\underline{\textbf{State representation:}}}
We represent the reference semantics as a labeled transition relation

\begin{equation}
    \mathcal{M} =
    \langle
        \mathcal{I},
        \mathcal{Q},
        \mathcal{X},
        \mathcal{G},
        \mathcal{R},
        \mathcal{O},
        \Delta
    \rangle ,
\end{equation}

where $\mathcal{I}$ is the set of interface identifiers,
$\mathcal{Q}$ is the complete set of modeled lifecycle states,
$\mathcal{X}$ contains per-interface protocol metadata,
$\mathcal{G}$ contains explicitly device-global metadata,
$\mathcal{R}$ is the modeled request alphabet,
$\mathcal{O}$ is the normalized observation space, and
$\Delta$ is the set-valued transition relation.
The lifecycle state set includes every state relevant to the tested requirements, including \st{ERROR} as defined by the
specification:

\begin{equation}
    \mathcal{Q} =
    \{
      \st{UNLOCKED},
      \st{LOCKED},
      \st{RUN},
      \st{ERROR}
    \}.
\end{equation}

The global reference configuration is

\begin{equation}
    \Sigma =
    \langle \sigma,g\rangle,
    \qquad
    \sigma :
    \mathcal{I} \rightarrow \mathcal{Q}\times\mathcal{X},
    \qquad
    g\in\mathcal{G}.
\end{equation}

For interface $i$, $\sigma(i)=\langle q_i,x_i\rangle$, 
where $q_i$ is its lifecycle state and $x_i$ records
interface-specific metadata, such as authorization values, report
validity, or profile-defined resources. Device-global values are
placed in $g$ only when their scope is explicitly defined as global by
the specification or profile.

% {\color{blue} what about...}

\vspace{0.05in}
\noindent\textit{\underline{\textbf{Permitted behavior:}}}
For request $r$, the model returns the set of permitted
successor-observation pairs:

\begin{equation}
    \Delta(\Sigma,r)
    \subseteq
    \mathcal{S}\times\mathcal{O},
    \label{eq:set-transition}
\end{equation}

where $\mathcal{S}$ is the set of reference configurations. A singleton
set represents behavior uniquely required by the specification.
Multiple elements represent alternatives permitted by optional,
profile-dependent, or implementation-defined requirements. An empty
set means that the request itself is outside the modeled input domain,
not that the DUT must reject it. Such requests are excluded from
conformance classification.
Additionally, this set-valued formulation prevents the model from treating one
permitted implementation choice as the only correct behavior. Where
the specification permits several error codes, successor states, or
response attributes, all permitted outcomes are retained.

\vspace{0.05in}
\noindent\textit{\underline{\textbf{Per-interface isolation:}}}
For a request $r_i$ whose normative scope is interface $i$, every
permitted successor must satisfy
\begin{equation}
    \forall
    \langle \Sigma',o\rangle
    \in \Delta(\Sigma,r_i),\;
    \forall j\neq i:
    \sigma'(j)=\sigma(j),
    \label{eq:isolation}
\end{equation}
unless a requirement explicitly permits a device-global effect. This formulation applies to lifecycle state and protected metadata, not just to the state value returned by a status request.

\vspace{0.05in}
\noindent\textit{\underline{\textbf{Lifecycle and error semantics:}}}
The model intentionally does not
promote implementation-derived behavior to normative status.
% Rule table moved to Section IV (sections/design.tex), 2026-11-15:
% \begin{table}[t]
% \caption{Semantic rule families represented by the reference model.
% Their exact applicability and permitted outcomes are defined by the
% requirements ledger.}
% \label{tab:rules}
% \vspace{-0.1in}
% \centering
% \footnotesize
% \setlength{\tabcolsep}{3pt}
% \begin{tabular}{@{}c P{6.6cm} c@{}}
% \toprule
% Rule & Modeled requirement family & Property \\
% \midrule
% 
% R1 &
% Permitted source states and outcomes for \msg{LOCK}. &
% P1, P2 \\
% 
% R2 &
% Permitted source states, authorization conditions, and outcomes for
% \msg{START}. &
% P2 \\
% 
% R3 &
% Binding and invalidation of profile-defined authorization metadata,
% when required. &
% P1, P2 \\
% 
% R4 &
% Permitted \msg{STOP} transitions, metadata invalidation, and recovery
% behavior. &
% P2, P4 \\
% 
% R5 &
% States and conditions in which an interface report is available and
% valid. &
% P1 \\
% 
% R6 &
% Per-interface scope of lifecycle state, authorization metadata, and
% evidence. &
% P3 \\
% 
% R7 &
% Required behavior for requests with no normal transition, including
% whether state is preserved or enters \st{ERROR}. &
% P1--P4 \\
% 
% R8 &
% Entry to, behavior within, and recovery from \st{ERROR}. &
% P1--P4 \\
% 
% R9 &
% Device-global operations and their permitted effects on existing
% interface lifecycles. &
% P3, P4 \\
% 
% R10 &
% Profile-defined resource allocation, release, and reuse. &
% P4 \\
% 
% \bottomrule
% \end{tabular}
% \vspace{-0.2in}
% \end{table}
If the specification does not define the trigger or recovery behavior
of \st{ERROR} for a tested request, the model permits all outcomes
consistent with the normative text. Findings that depend on selecting
one unresolved interpretation are classified as specification
ambiguities or profile observations, not DUT violations.

\vspace{0.05in}
\noindent\textit{\underline{\textbf{Reference-state sets:}}}
Because the specification may permit multiple successor states, the
harness maintains a belief set $B_k$ of reference configurations
consistent with the DUT observations through step $k$. Initially, $B_0 = \{\Sigma_0\}$.
After request $r_k$ and normalized DUT observation $o_k^{\mathrm{dut}}$,
the belief set becomes

\begin{equation}
    B_k =
    \left\{
      \Sigma'
      \;\middle|\;
      \begin{array}{l}
      \exists \Sigma\in B_{k-1},
      \exists o:
      \langle\Sigma',o\rangle\in\Delta(\Sigma,r_k)
      \\[2pt]
      {}\land\
      o_k^{\mathrm{dut}}\preceq_{\mathrm{dut}} o
      \end{array}
    \right\}.
    \label{eq:belief}
\end{equation}

The relation $\preceq_{\mathrm{dut}}$ compares only fields observable
through the selected DUT integration. Thus, an unexposed internal
field cannot by itself produce a mismatch. Conformance is lost at step
$k$ exactly when $B_{k-1}\neq\emptyset$ and $B_k=\emptyset$.

% \begingroup\color{red}
\subsection{Semantic Trace Generation}\label{sec:agent}

We use a lightweight controller to create and run valid TDISP request
sequences without manual input. The controller selects requests from a
defined set and checks all field constraints before execution. It can
reorder, repeat, or omit requests, reuse values from earlier responses,
and interleave requests for different interfaces. These operations test
invalid request orders, stale values, recovery paths, and interactions
between interfaces. Returned values can supply fields for later
requests, but they do not define correct behavior. The controller also
resets and replays each target and records its responses. The reference
model determines whether each response follows the specification. We use
bounded enumeration or rule-based selection with a fixed random seed to
make the experiments repeatable.

\subsection{Conformance Testing Harness}
\label{sec:harness}

Figure~\ref{fig:equivalence} shows the lockstep harness. Each logical request is applied to the DUT and the current set of reference states. The harness normalizes the DUT response, updates the reference belief set using Equation~\ref{eq:belief}, and records any violation if no permitted reference execution matches the observation.

\vspace{0.05in}
\noindent\textit{\underline{\textbf{DUT integration:}}}
A target-specific adapter exposes
    $\mathsf{initialize}$,
    $\mathsf{submit}$,
    $\mathsf{observe}$, and
    $\mathsf{reset}$ condtiions.
The adapter translates a logical request into the DUT's native API or transport representation, invokes the unmodified responder, and extracts externally observable behavior. 

For each DUT we seperately record: the source revision, configuration, and build flags;  whether callbacks are sample, reference, or production-intended implementations; whether the tested path includes message framing, SPDM secured sessions, transport handling, and host-side policy; and whether the request sequence is reachable by the adversary defined in the threat model.
The normalized observation is recorded as 
\begin{equation}
    o =
    \langle a,e,s,p\rangle,
\end{equation}
where $a$ is the acceptance class, $e$ is the normalized error class, $s$ is an externally observable lifecycle state, and $p$ contains relevant response attributes, such as report availability, interface identity, authorization metadata, and report content or digest.
A field is compared only if it is both observable and constrained by the applicable requirement. Optional fields and implementation-defined error distinctions are represented as sets of permitted values.

\vspace{0.05in}
\noindent\textit{\underline{\textbf{State observation:}}}
The harness does not insert hidden protocol requests. If lifecycle state is observed using \msg{GET\_STATE} or another protocol request, that request is included explicitly in the executed trace and applied to both the DUT and the model. Direct instrumentation may be used only when it is shown to be read-only and is reported as a separate white-box observation channel. Primary black-box conformance results depend only on protocol-visible behavior.

\vspace{0.05in}
\noindent\textit{\underline{\textbf{Bounded conformance:}}}
Let $o_k^{\mathrm{dut}}$ be the DUT observation at step $k$, and let $B_k$ be the corresponding reference belief set. The DUT conforms to trace $\tau$ when
\begin{equation}
    \forall k\in\{1,\ldots,|\tau|\}:
    B_k\neq\emptyset.
    \label{eq:trace-conformance}
\end{equation}
For bounded trace set $\mathcal{T}_{L,m,A}$, the checked property is
\begin{equation}
    \forall\tau\in\mathcal{T}_{L,m,A}:
    \forall k\leq|\tau|:
    B_k\neq\emptyset.
\end{equation}
This establishes only bounded observational conformance for the declared model, profile, alphabet, integration level, and observation channel. Note that it does not prove anything about longer traces, unmodeled requests, internal state, or end-to-end exploitability.

\color{black}

\subsection{Violation Classification with Output Monitor}
\label{sec:classification}

A \emph{first-order violation} occurs at step $k$ when the DUT conforms
through step $k-1$, but its next observation does not match any
permitted model outcome: $B_{k-1}\neq\emptyset \quad\land\quad B_k=\emptyset$.
Thus, each reported violation has a conforming prefix. This rule prevents the harness from counting later effects of an earlier violation as new violations. For the final request $r_k$, the set of permitted outcomes is
% \vspace{-0.2in}

\begin{equation}
    \mathcal{A}_k =
    \bigcup_{\Sigma\in B_{k-1}}
    \Delta(\Sigma,r_k).
\end{equation}

\noindent The harness compares the DUT observation with all outcomes in $\mathcal{A}_k$. It assigns one of the following classes:

\begin{compactitem}
    \item $\mathsf{FA}$: false accept. The DUT accepts a request that
    all applicable model outcomes reject.

    \item $\mathsf{FR}$: false reject. The DUT rejects a request that
    all applicable model outcomes accept.

    \item $\mathsf{SM}$: state mismatch. The acceptance result is
    permitted, but the observed lifecycle state is not permitted.

    \item $\mathsf{AM}$: attribute mismatch. The acceptance result and
    lifecycle state are permitted, but a constrained response
    attribute is not permitted.

    \item $\mathsf{M}$: match. At least one model outcome matches all
    constrained and observable parts of the DUT response.
\end{compactitem}
\vspace{0.05in}

\noindent For classification, let
$\rho_{\mathrm{dut}}=\langle e_{\mathrm{dut}},p_{\mathrm{dut}}\rangle$
contain the normalized error class and the relevant response attributes. An error-class difference is part of an attribute mismatch only when the applicable requirement specifies that error class. Otherwise, the harness records the difference as implementation information.
Algorithm~\ref{alg:outcome-classification} applies the classes in priority order. Acceptance mismatches take priority over other violations.

\begin{algorithm}[h]
\caption{Classification of a Harness Observation}
\label{alg:outcome-classification}
\small
\Input{
    $a_{\mathrm{dut}}$;
    $\mathcal{A}_k$;
    $s_{\mathrm{dut}}$;
    $\rho_{\mathrm{dut}}$
}
\Output{
    One of
    $\{\mathsf{FA},\mathsf{FR},\mathsf{SM},
      \mathsf{AM},\mathsf{M}\}$
}

\Switch{\textnormal{\textbf{true}}}{

    \Case{
        $a_{\mathrm{dut}}=\mathsf{accept}
        \;\land\;
        \forall\langle\Sigma',o\rangle\in\mathcal{A}_k:
        a(o)=\mathsf{reject}$
    }{
        \Return $\mathsf{FA}$ \tcp*[r]{False accept}
    }

    \Case{
        $a_{\mathrm{dut}}=\mathsf{reject}
        \;\land\;
        \forall\langle\Sigma',o\rangle\in\mathcal{A}_k:
        a(o)=\mathsf{accept}$
    }{
        \Return $\mathsf{FR}$ \tcp*[r]{False reject}
    }

    \Case{
        $\operatorname{PermittedAcceptance}
          (a_{\mathrm{dut}},\mathcal{A}_k)
        \;\land\;
        \neg\operatorname{PermittedState}
          (s_{\mathrm{dut}},a_{\mathrm{dut}},\mathcal{A}_k)$
    }{
        \Return $\mathsf{SM}$ \tcp*[r]{State mismatch}
    }

    \Case{
        $\operatorname{PermittedAcceptance}
          (a_{\mathrm{dut}},\mathcal{A}_k)
        \;\land\;
        \operatorname{PermittedState}
          (s_{\mathrm{dut}},a_{\mathrm{dut}},\mathcal{A}_k)
        \;\land\;
        \neg\operatorname{PermittedAttributes}
          (\rho_{\mathrm{dut}},
           s_{\mathrm{dut}},
           a_{\mathrm{dut}},
           \mathcal{A}_k)$
    }{
        \Return $\mathsf{AM}$ \tcp*[r]{Attribute mismatch}
    }

    \Other{
        \Return $\mathsf{M}$ \tcp*[r]{Permitted outcome}
    }
}
% \vspace{-0.1in}
\end{algorithm}

\vspace{0.05in}
\noindent\textit{\underline{\textbf{Violation records:}}}
For each confirmed violation, the harness creates a record in the
format shown in Listing~\ref{fig:violation-record}. The record links
the observed result to the applicable requirement, permitted outcomes,
and shortest witness found within the declared bounds.

\begin{figure}
    \centering
    \input{fig/report}
    \vspace{-0.1in}
    \caption{Violation report template}
    \label{fig:violation-record}
    \vspace{-0.1in}
\end{figure}

\vspace{0.05in}
\noindent\textit{\underline{\textbf{Counting rules:}}} We report results at four levels:

\begin{compactitem}
    \item A \textit{witness} is one request sequence that produces a first-order violation.

    \item A \textit{conformance signature} identifies one incompatible combination of requirement, precondition, request, and observed
    outcome.

    \item A \textit{code defect} is an implementation fault that causes one or more conformance signatures.

    \item A \textit{security scenario} is a reachable effect under the stated deployment and threat-model assumptions.
\end{compactitem}

Different witnesses can have the same conformance signature. The harness counts that signature once. It groups multiple signatures into one code defect only when code analysis, a correcting patch, or maintainer confirmation shows a common cause. Similar observations alone are not sufficient for this grouping.
% We report witness, signature, defect, and security-scenario counts separately. Primary conformance counts include only confirmed first-order signatures. They exclude duplicate witnesses, implementation observations, specification ambiguities, and downstream consequences.

\subsection{Identifying First-Order Violations}
\label{sec:continue}

We report only the first conformance violation in each trace. Later responses may show its effect, but are treated as downstream consequences because the DUT and model no longer share a conforming history. A later observation is reported independently only if it can be reproduced from reset with a conforming prefix.
For exhaustive search, the first witness is shortest within the tested trace space. For other search policies, we minimize each witness by removing requests and simplifying values while preserving the same violation signature.

\subsection{Reachability and Security Interpretation}
\label{sec:reachability}

A handler-level violation does not by itself show that the sequence is reachable in a deployed platform. Transport, secured sessions, host policy, and interface ownership checks may block it. We therefore report the highest confirmed reachability level for each identified violation:

\begin{compactitem}
    \item \textit{S0: Handler reachable.} The sequence reaches the TDISP handler through a direct API.
    \item \textit{S1: Transport reachable.} The sequence reaches the handler through the normal transport path.
    \item \textit{S2: Secured-session reachable.} The sequence occurs in an established SPDM secured session.
    \item \textit{S3: Platform reachable.} The sequence passes host, device-policy, and ownership checks.
    \item \textit{S4: Adversary reachable.} An actor in the threat model can cause the sequence.
\end{compactitem}

Each level includes the conditions of lower levels. \rev{A result at S0 shows that the firmware accepts a request the lifecycle forbids; whether an adversary can cause that request in a deployed platform (S3 or S4) must be established separately.} For cross-interface findings, we additionally state whether one actor can address both interfaces and control the required values.

\section{Experiments}
\label{sec:experiments}

\begingroup\revcolor Splitting lifecycle state and decisions across firmware components leaves room for ambiguity, inconsistency, and security flaws. Whether implementations split them in practice, and whether the split leads to failures, is an empirical question. To answer it, we apply our checker to the three public TDISP implementations. We ask three questions. First, where does each implementation place lifecycle enforcement, and do the implementations agree? Second, does that placement lead the device to accept requests the lifecycle forbids? Third, do the existing tests of each project detect these failures?\endgroup

\subsection{Experimental Setup}

We implemented the test harness, reference model, trace generator, and other supporting scripts in Python. We used Z3~\cite{de2008z3} to represent the allowed TDISP states, requests, and state changes in the reference model. All experiments ran on a computer with an AMD Ryzen~5 7235HS processor, 30\,GB of memory, and Ubuntu~26.04.

\vspace{0.05in}
\noindent\textit{\underline{\textbf{Designs under Test:}}}
We used three open-source TDISP implementations: Caliptra MCU firmware~\cite{caliptra-mcu-sw}, DMTF spdm-emu with libspdm~\cite{dmtf-spdm-emu,dmtf-libspdm}, and spdm-rs~\cite{spdm-rs}. For each implementation, we tested the responder without changing its source code. We used Caliptra MCU commit \texttt{911d452a}, spdm-emu commit \texttt{16119ea4}, and spdm-rs commit \texttt{c8b574f} for the experiments. We implemented target-specific adapters that submit TDISP requests to each responder in separate experiments. These adapters exercise the responder through its available test or emulation interface and do not modify the target source code. Unless stated otherwise, the experiments evaluate responder-level behavior and do not establish reachability through the complete transport, SPDM secured-session, host-policy, or interface-ownership path.

\vspace{0.05in}
\noindent\textit{\underline{\textbf{Baseline Tests:}}}
For spdm-emu, we also used the test cases provided through the \texttt{spdm\_responder\_emu} program. These experiments test the TDISP responder only; they do not establish an SPDM secured session. %Thus, our findings show responder-level behavior and do not by themselves show that the same sequence is reachable in a complete deployed platform.

\subsection{Overview of Results}
\label{sec:results-overview}

Table~\ref{tab:patterns} summarizes the 32 differences between the responders and the reference model. These include eight false accepts (\FA), eight state mismatches (\SM), and ten false rejects (\FR). The remaining observations include \rev{four attribute mismatches}, one resource-exhaustion issue, and one timing issue.

% GENERATED by artifact/gen_tables.py from findings.yaml. Do not edit.
\providecommand{\toprule}{\hline}
\providecommand{\midrule}{\hline}
\providecommand{\bottomrule}{\hline}
\begin{table*}[h]
\centering
\caption{All 32 divergences by pattern and responder. FA: false accept, SM: state mismatch, FR: false reject, AM: attribute mismatch. Violations highlighted in \textbf{Bold} text need two or more interfaces to replicate. 
%$^{\dagger}$non-default: spdm-device-sample copy of the device library. %$^{\P}$CAL-STOPU: Asserted by the upstream tests. $^{\P\P}$EMU-R6b: A divergence only if VERSION is state-neutral.
}
\label{tab:patterns}
\vspace{-0.1in}
\footnotesize
\setlength{\tabcolsep}{3pt}
\begin{tabular*}{\textwidth}{@{\extracolsep{\fill}}l >{\raggedright\arraybackslash}p{200pt} l l l@{}}
\toprule
Class & Pattern & Caliptra MCU & spdm-emu & spdm-rs \\
\midrule
FA & START accepted without the interface's valid LOCK nonce & \textbf{CAL-B2} & EMU-R3b$^{\dagger}$ & \textbf{RS-1} \\
 & Report served outside LOCKED/RUN & \textbf{CAL-E2} & EMU-R5 & \textbf{RS-E2} \\
 & Second LOCK accepted on a locked/running interface & \textbf{CAL-D2} & -- & \textbf{RS-2} \\
\midrule
SM & Request on one interface changes another's state & \textbf{CAL-X}, \textbf{CAL-1} & \textbf{EMU-R6} & \textbf{RS-X}, \textbf{RS-ALIAS}, \textbf{RS-ERRX} \\
 & Request changes state where it should not (same interface) & -- & EMU-R6b & RS-ERRU \\
\midrule
FR & Legal request refused because of another interface & \textbf{CAL-2} & \textbf{EMU-1} & \textbf{RS-4} \\
 & Legal STOP (or exit from ERROR) refused & CAL-STOPU & EMU-2 & RS-ERRT, RS-STOPL, RS-5 \\
 & Correct nonce rejected & CAL-DCLOB & EMU-R3a & -- \\
\midrule
AM & Constrained response attribute mismatch
   & CAL-C, CAL-3
   & EMU-3
   & RS-6 \\
   \midrule
Other & Resource, timing, or informational observations
      & CAL-4
      & --
      & RS-3 \\
\midrule
\multicolumn{2}{@{}l}{Total (FA/SM/FR/AM/Other)} & 11 (3/2/3/2/1) & 8 (2/2/3/1/0) & 13 (3/4/4/1/1) \\
\bottomrule
\end{tabular*}
\vspace{-0.2in}
\end{table*}

The most important findings are false accepts and cross-interface state errors. A false accept means that the responder returns success for a request that the TDISP lifecycle should reject. A cross-interface error means that a request for one interface changes the state, report, or authorization data of another interface. Both outcomes can cause the host to make a decision using incorrect device state.

\subsection{Lifecycle Violations in Public Responders}
\label{sec:results-violations}

This section examines the main lifecycle violations found in the three evaluated responders.

\vspace{0.05in}
\noindent\textit{\underline{\textbf{False accepts:}}} The evaluated configurations of all three responders contain false accepts. 

\noindent In Caliptra, a stale nonce can be used to start an interface after it was stopped (CAL-B2). The responder accepts \msg{START} even though the interface is again in \st{CONFIG\_UNLOCKED} and has not been locked with a new nonce. The existing test uses the order \msg{LOCK}$\rightarrow$\msg{START}$\rightarrow$\msg{STOP}; it does not test the reordered sequence that exposes the error.

\noindent In spdm-rs, a nonce issued for one interface can start another interface (RS-1). As a result, an interface can reach \st{RUN} without being locked. Caliptra and spdm-rs also return a report for an interface that was never locked when another interface has been locked (CAL-E2 and RS-E2). These responses provide evidence for the wrong interface state.

\noindent spdm-emu returns a report after \msg{STOP}, when the interface is already \st{CONFIG\_UNLOCKED} (EMU-R5). In the configuration that loads reports from a file, the responder can return an old report after the interface configuration has changed. The old report remains available until a new \msg{LOCK} request updates it.

\vspace{0.05in}
\noindent\textit{\underline{\textbf{Cross-interface state errors:}}}
Several findings show that the responders do not keep lifecycle state separately for each interface. In Caliptra, locking I1 changes the reported state of I2 (CAL-1), and stopping I2 can stop I1 (CAL-X). spdm-rs shows the same behavior (RS-ALIAS and RS-X). Thus, an operation for one interface can change the state or evidence returned for another interface.

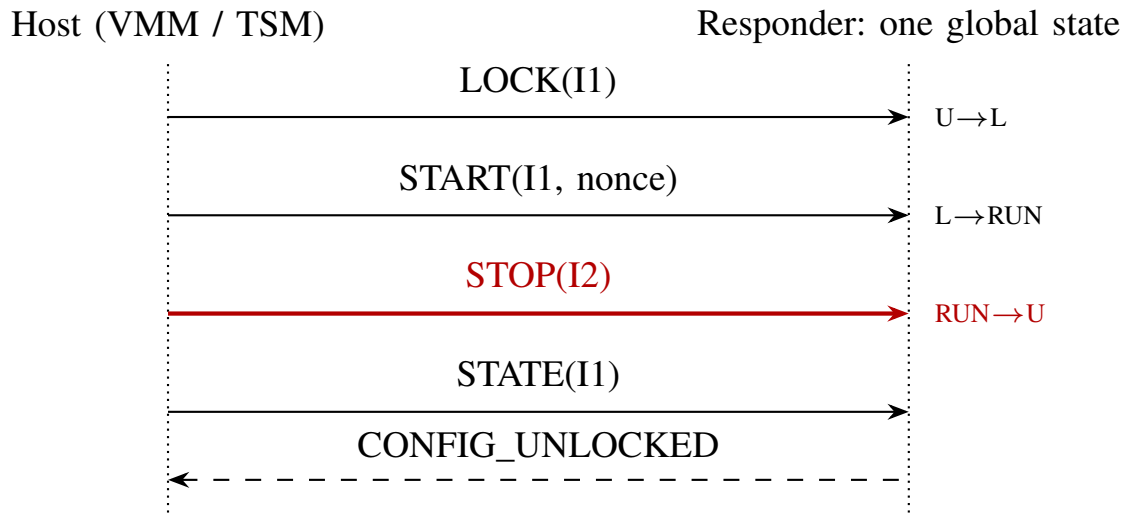
\begin{figure}[h]
\centering
\begin{tikzpicture}[>={Stealth[length=4pt]}, font=\scriptsize]
\node (h) at (0,0) {Host (VMM / TSM)};
\node (r) at (4.9,0) {Responder: one global state};
\draw[densely dotted] (0,-0.25) -- (0,-3.25);
\draw[densely dotted] (4.9,-0.25) -- (4.9,-3.25);
\draw[->] (0,-0.6) -- node[above] {LOCK(I1)} (4.9,-0.6);
\node[right, font=\tiny] at (4.95,-0.6) {U$\to$L};
\draw[->] (0,-1.25) -- node[above] {START(I1, nonce)} (4.9,-1.25);
\node[right, font=\tiny] at (4.95,-1.25) {L$\to$RUN};
\draw[->, red!70!black, thick] (0,-1.9) -- node[above] {STOP(I2)} (4.9,-1.9);
\node[right, font=\tiny, red!70!black] at (4.95,-1.9) {RUN$\to$U};
\draw[->] (0,-2.55) -- node[above] {STATE(I1)} (4.9,-2.55);
\draw[<-, dashed] (0,-3.0) -- node[above] {CONFIG\_UNLOCKED} (4.9,-3.0);
\end{tikzpicture}
\vspace{-0.1in}
\caption{CAL-X on the unmodified Caliptra emulator driver. The driver keeps one \texttt{Cell<TdiStatus>} for all interfaces; therefore, \msg{STOP} for I2 takes the running I1 out of \st{RUN}. spdm-rs behaves the same (RS-X).}
\label{fig:calx}
\end{figure}

Figure~\ref{fig:calx} shows one example. The host locks and starts I1, then sends \msg{STOP} for I2. Because the responder keeps one shared state, it changes the state of I1 from \st{RUN} to \st{CONFIG\_UNLOCKED}. A later state request for I1 therefore returns the wrong result.

\vspace{0.05in}
\noindent\textit{\underline{\textbf{Rejected legal requests:}}}
The responders also reject requests that should be allowed. For example, each responder has cases where one interface prevents another interface from being locked (CAL-2, EMU-1, and RS-4). Some responders also reject \msg{STOP} in states where it is needed to return to a safe state. These errors affect availability and recovery rather than directly allowing an invalid lifecycle transition.

\subsection{Root Causes for the Violations}
\label{sec:results-cause}

Table~\ref{tab:enforcement} shows where each responder checks the TDISP lifecycle. In all three designs, most lifecycle decisions are made in \rev{device-specific code} rather than in the \rev{protocol core}. The \rev{sample device-specific code keeps} one state for the whole device instead of one state for each interface.

\rev{The implementations are also inconsistent with one another. Caliptra checks the start nonce in the protocol core and every other rule in device-specific code; spdm-emu checks no rule in its protocol core and performs no report check anywhere; and spdm-rs makes every decision in device-specific code. As a result, the same request sequences produce different replies across implementations: for example, Caliptra and spdm-rs accept a second \msg{LOCK} on a locked interface, while spdm-emu rejects it. The division of responsibility is also ambiguous. The Caliptra documentation states that the protocol core owns ``protocol state'' while device-specific code supplies ``interface state transitions''~\cite{caliptra-mcu-sw}, which leaves unclear which layer must decide whether a request is permitted. Neither of the other two projects states which layer is responsible.}

% GENERATED by artifact/gen_tables.py from enforcement.yaml. Do not edit.
\begin{table}[h]
\centering
\caption{Where each lifecycle check is enforced. cb = \rev{device-specific code}, core = protocol core,
global = one state shared by all interfaces, per-if = per interface.}
\label{tab:enforcement}
\vspace{-0.1in}
\footnotesize
\setlength{\tabcolsep}{3pt}
\begin{tabular}{@{}l c c c@{}}
\toprule
Check & Caliptra & spdm-emu & spdm-rs \\
\midrule
LOCK (from UNLOCKED) & cb $\cdot$ global & cb $\cdot$ global & cb $\cdot$ global \\
START: state (from LOCKED) & cb $\cdot$ global & cb $\cdot$ global & cb $\cdot$ global \\
START: nonce & core $\cdot$ per-if$^{a}$ & cb $\cdot$ global & cb $\cdot$ global \\
STOP & cb $\cdot$ global & cb $\cdot$ global & cb $\cdot$ global \\
GET\_REPORT (in LOCKED/RUN) & cb $\cdot$ global$^{b}$ & none$^{c}$ & cb $\cdot$ global \\
\bottomrule
\end{tabular}
% \par\smallskip\raggedright\scriptsize $^{a}$Stored before the driver authorizes LOCK and not cleared by STOP, so it does not gate re-entry (CAL-B2, CAL-DCLOB). $^{b}$Driver reports length 0 while unlocked; the core then rejects on its offset check. $^{c}$No state check; pre-LOCK requests fail only because the report size is 0 (EMU-R5, EMU-3).
\end{table}

In Caliptra, the \rev{sample device-specific code (its emulator driver)} uses one \texttt{Cell<TdiStatus>} value for all interfaces. In spdm-emu, one shared context is reset when a \msg{VERSION} request is processed. In spdm-rs, the \rev{sample device-specific code} uses one shared \texttt{DeviceContext}. These choices explain the cross-interface findings: a request changes the one shared state, and every interface then observes that changed state.
Caliptra stores the start nonce separately for each interface in the protocol core. However, this check does not prevent the stale-nonce case because the nonce is saved before the \rev{device-specific code} accepts the \msg{LOCK} request and is not cleared by \msg{STOP}. Therefore, keeping only one part of the lifecycle in the core is not sufficient.
%The common problem is that the protocol core and device callback do not have a clear division of responsibility for lifecycle decisions. The callback must perform device-specific work, such as freezing a configuration or preparing a report. However, deciding whether a request is allowed depends only on the documented TDISP lifecycle and the state of the addressed interface. This decision should therefore be owned by the shared protocol core, which already receives the interface identifier and can keep state separately for each interface.

% GENERATED by artifact/gen_tables.py from results run1/search-*.log (run2 identical). Do not edit.
\begin{table}[h]
\centering
\vspace{-0.1in}
\caption{Violations identified with two interfaces, stopping at the first violation per sequence vs. continuing past it. Violations = FA + SM signatures; false rejects = FR.}
\label{tab:explore}
\vspace{-0.1in}
\footnotesize
\setlength{\tabcolsep}{4pt}
\begin{tabular}{@{}l r r r r@{}}
\toprule
 & \multicolumn{2}{c}{Violations} & \multicolumn{2}{c}{False rejects} \\
\cmidrule(lr){2-3}\cmidrule(l){4-5}
Responder & stop & cont. & stop & cont. \\
\midrule
Caliptra MCU & 2 & 28 & 2 & 16 \\
spdm-emu & 12 & 31 & 4 & 22 \\
spdm-rs & 14 & 76 & 2 & 16 \\
\bottomrule
\end{tabular}
\vspace{-0.1in}
\end{table}

\subsection{Effect of Lockstep Conformance Checking}
\label{sec:results-lockstep}

The lockstep model finds violations that ordinary crash-based testing does not detect. In order to illustrate this, we ran the same 1,118,480 request sequences against each responder with the reference model disabled and with sanitizers enabled (such that inputs are valid in all the cases). None of the runs produced a crash report. This is expected because the requests are well-formed and the responders return valid messages. %The error is in the meaning of the successful response, not in message parsing or memory safety.

\begin{figure}[h]
\centering
\vspace{-0.05in}
\begin{tikzpicture}
\begin{axis}[
  ybar, bar width=9pt, width=\columnwidth, height=4.2cm,
  symbolic x coords={Caliptra MCU,spdm-emu,spdm-rs}, xtick=data, xtick pos=bottom, ytick pos=left,
  enlarge x limits=0.25,
  ylabel={Distinct violations}, ymin=0, ymax=90,
  nodes near coords, nodes near coords style={font=\scriptsize},
  legend style={at={(0.05,0.9)}, anchor=north west, font=\scriptsize},
  every axis label/.style={font=\footnotesize},
  tick label style={font=\footnotesize}]
\addplot [fill=black!80, draw=black!80!black]  table[x=responder, y=stop_first, col sep=comma, comment chars={\#}] {sections/fig4_data.csv};
\addplot [fill=gray!75, draw=gray!90!black] table[x=responder, y=continue_past, col sep=comma, comment chars={\#}] {sections/fig4_data.csv};
\legend{Stop at first violation, Continue past violations}
\end{axis}
\end{tikzpicture}
\vspace{-0.1in}
\caption{Distinct violation signatures (FA + SM) with two interfaces.}
\label{fig:explore}
\end{figure}
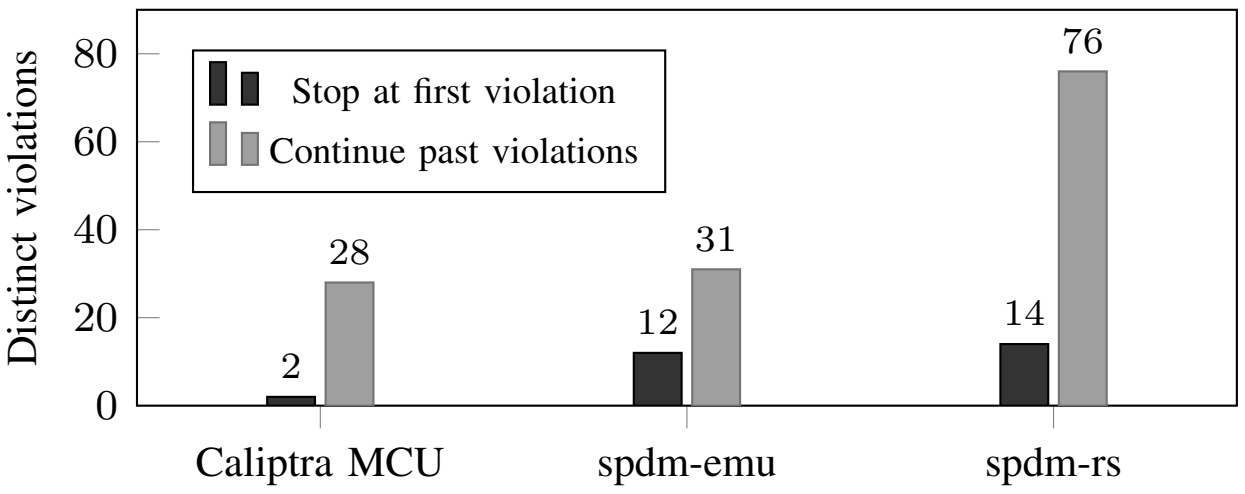

\rev{Early violations also hide later ones.} Table~\ref{tab:explore} shows the result for sequences of up to five requests across two interfaces. For Caliptra, stopping at the first violation finds two distinct false-accept or state-mismatch signatures, while continuing finds 28. The same pattern appears in spdm-emu and spdm-rs. This illustrates that a shared-state error can occur early in a trace and hide later violations. For example, after one interface is locked, another interface may already report the wrong state. If the search stops there, it does not reach later requests that expose stale nonces, incorrect reports, or failed recovery behavior. \rev{We use the continued runs only to expose such hidden violations. The signatures in Table~\ref{tab:explore} that reproduce from reset with a conforming prefix, as Section~\ref{sec:continue} requires, are the findings reported in Table~\ref{tab:patterns}.}

\subsection{Comparison with Existing Tests}
\label{sec:results-existing-tests}

The existing project tests do not detect the reported lifecycle violations. Caliptra's built-in tests pass with the findings present. The evaluated libspdm and spdm-rs test suites do not include TDISP lifecycle tests. Caliptra also passes the TDISP validator flow used in its continuous-integration setup. These tests mainly use one interface and a legal request order. They therefore show that a responder can complete an expected lifecycle flow, but they do not test whether the responder rejects illegal orders, clears state after \msg{STOP}, or keeps state separate across interfaces. In contrast, our checker compares every response with the set of outcomes allowed by the lifecycle model and explores reordered
and cross-interface request sequences.

% We also used mutation testing to assess the sensitivity of the existing tests and of our reference-model checker. Using \texttt{cargo-mutants}~\cite{cargo-mutants} we generated 82 modified versions of Caliptra's TDISP handler. Of these, 39 did not compile, leaving 43 versions for testing. The upstream tests detected 38, while the reference-model checker detected 37; both detected 35. The checker alone detected two changes: one removed a bound on report data, and the other made every interface use the first interface's state. 
% The upstream tests alone detected three changes to
% \msg{GET\_TDISP\_CAPABILITIES}, which is outside the current reference model.

\begingroup\revcolor
\vspace{0.05in}
\noindent\textit{\underline{\textbf{Summary:}}}
Each failure we observe traces to the split of lifecycle state and decisions across firmware components. Where the decision was left to device-specific code, interfaces were not kept apart. Where it was divided between the protocol core and device-specific code, the decision and its state fell out of step. Section~\ref{sec:centralize} shows that this split is unnecessary, and that keeping lifecycle state and decisions together in the protocol core removes the cause of every reported failure.
\endgroup

\subsection{Limitations}
\label{sec:results-limitations}

% Our findings are responder-level results. The experiments directly invoke the TDISP responder and do not establish that every reported sequence can occur through a full platform deployment. In particular,
We do not conduct the experiments with a \rev{TSM} and a secured SPDM session. The current model focuses on the main lifecycle requests and does not cover all TDISP behavior, including capability messages, P2P operations, MMIO operations, and vendor-specific operations. In addition, the Caliptra cross-interface results use its provided emulator driver.

\color{black}
\begingroup\revcolor
\section{Centralizing the Lifecycle}
\label{sec:centralize}
% \color{red}
 This section draws on Sections~\ref{sec:design} and~\ref{sec:experiments} to examine the risks of splitting lifecycle enforcement across the protocol core and device-specific code. %It then presents a core-owned design that centralizes common lifecycle state and decisions while leaving hardware-dependent work to device-specific code.

% \color{black}
\vspace{0.05in}
\noindent\textit{\underline{\textbf{Splitting is unnecessary:}}}
Apart from faults that the device itself reports, no lifecycle rule reads a device-specific value (Table~\ref{tab:rules}), so no lifecycle decision requires information that only device-specific code holds. Only the work that follows the decision does. There is therefore no functional reason to place any part of the lifecycle in device-specific code.

\vspace{0.05in}
\noindent\textit{\underline{\textbf{Splitting adds risk:}}}
Splitting the lifecycle adds two ways for it to fail. Where the decisions are left to device-specific code, nothing requires it to keep the interfaces apart; the sample device-specific code of each implementation keeps one state for the whole device (Section~\ref{sec:experiments}). Where the decisions are divided between the protocol core and device-specific code, each layer holds part of the state, and a transition in one layer can leave the other part stale; in Caliptra, a \msg{STOP} handled by device-specific code leaves the nonce in the core valid.

\vspace{0.05in}
\noindent\textit{\underline{\textbf{Where the lifecycle can reside:}}}
The TSM cannot observe the state of the device, and device-specific code is written separately for each device. The protocol core is the one component that every request passes through and every device shares, so it can hold the state of all interfaces and make every decision.

\vspace{0.05in}
\noindent\textit{\underline{\textbf{Design:}}}
In a core-owned lifecycle, the protocol core keeps a table indexed by interface identifier that holds, for each interface, its lifecycle state, its authorization metadata (e.g., a start nonce, where the profile requires one), and whether its report is current. For each request, the core first checks the request against the table. It rejects any request that the lifecycle forbids without invoking device-specific code. For a permitted request, it invokes device-specific code to perform the work and updates the table only after the work succeeds. Device-specific code reports events that it detects (e.g., a fault) to the core, which applies the corresponding transition. Vendors are then responsible only for performing the work and ensuring that it is done correctly. Since the protocol core contains nothing device-specific, the lifecycle can be implemented in open, shared code that anyone can inspect, while each vendor keeps its proprietary hardware work in device-specific code. Note that device-specific code remains trusted for that work: if it enables access to memory for the wrong interface, the core cannot prevent it. A core-owned lifecycle thus removes the conditions behind the failures in Section~\ref{sec:experiments}, but not errors in that work.
\endgroup

% \vspace{-0.1in}
\needspace{6\baselineskip}
\section{Conclusion}
\label{sec:conclusion}

% TDISP device admission depends on the responder enforcing a separate lifecycle for each trusted device interface. A responder that returns success for a request that should fail can cause the host to rely on incorrect device state or evidence. These false accepts do not require a malformed message, crash, or memory-safety failure, and are therefore missed by tests that rely only on fixed legal flows, crashes, or sanitizer reports.

\begingroup\revcolor
We showed that ambiguities in the TDISP specification regarding where lifecycle state and decisions reside can lead to security vulnerabilities in device firmware. We developed a formal model of the TDISP lifecycle and a tool that checks device firmware against it, and showed that splitting lifecycle state and decisions across the shared protocol core (commonly open source) and device-specific code (commonly proprietary) can cause a device to accept requests the lifecycle forbids. We found 8 such false accepts across three public implementations, none of which were detected by existing tests. We further showed that such splitting is unnecessary: since the lifecycle depends only on protocol state, it can be kept entirely in the shared protocol core. Importantly, our approach is general and can be applied to other device protocols in which the host observes a state machine only through replies, such as SPDM session management and IDE key management. As accelerators become central to powering modern big data workloads, our work enables platforms to check not only which firmware a device runs, but whether it enforces the lifecycle correctly.
\endgroup

% Previous conclusion (2026-11-14), kept for reference:
% We presented bounded model-based conformance checking for TEE device interface security protocol implementations. Our method runs a specification-derived, per-interface reference model alongside an unmodified responder and compares every response with the outcomes allowed by the lifecycle. It explores short, well-formed request sequences across multiple interfaces and reports the shortest sequence that exposes an invalid acceptance, state change, or response attribute. Across Caliptra MCU firmware, DMTF spdm-emu, and spdm-rs, the checker found 32 differences from the model, including false accepts in all three responders. The main cause of the cross-interface violations is that lifecycle checks are delegated to device-specific callback code that keeps one shared state for the device rather than separate state for each interface. Existing test cases, validator flows, crashes, and sanitizer reports did not detect these semantic errors because the responders continued to process well-formed requests and return valid responses. Our approach is applicable beyond TDISP, where the specification defines the required external behavior but vendors may place enforcement across a shared protocol core, device-specific firmware, and hardware. It therefore does not depend on access to a vendor reference implementation, internal assertions, or a crash-based oracle. Instead, correctness is defined by an independently derived, set-valued model of the documented lifecycle.

\section{Acknowledgment}
\label{sec:ack}

We thank Krishna Balu Somalaram for his open-source contributions and the \texttt{caliptra-mcu-sw} maintainers for addressing issues related to our findings (\href{https://github.com/chipsalliance/caliptra-mcu-sw/issues/2191}{\#2191}, \href{https://github.com/chipsalliance/caliptra-mcu-sw/issues/2190}{\#2190}).

\newpage

\bibliographystyle{IEEEtran}
\bibliography{reference}

@techreport{intel352723,
  author      = {{Intel Corporation}},
  title       = {Software Enabling for {Intel} {TDX} in Support of {TEE-I/O}},
  institution = {Intel Corporation},
  number      = {352723-001, Revision 1.00},
  month       = sep,
  year        = {2022}
}

@misc{dsp0274,
  author={{DMTF}},
  title={Security Protocol and Data Model ({SPDM}) Specification},
  howpublished={DSP0274, Version 1.4.1},
  year={2026}
}

@misc{dsp0277,
  author={{DMTF}},
  title={Secured Messages using {SPDM} Specification},
  howpublished={DSP0277, Version 1.3.0},
  year={2025}
}

@misc{caliptra-mcu-sw,
  title        = {caliptra-mcu-sw: {Caliptra} {MCU} firmware and software},
  author       = {{CHIPS Alliance}},
  howpublished = {\url{https://github.com/chipsalliance/caliptra-mcu-sw}},
  note         = {Commit 911d452a; accessed 2026-09-26}
}

@misc{dmtf-spdm-emu,
  title        = {spdm-emu: {SPDM} emulator},
  author       = {{DMTF}},
  howpublished = {\url{https://github.com/DMTF/spdm-emu}},
  note         = {Commit 16119ea4; accessed 2026-09-24}
}

@misc{dmtf-libspdm,
  title        = {libspdm},
  author       = {{DMTF}},
  howpublished = {\url{https://github.com/DMTF/libspdm}},
  note         = {Commit 5a41e6cd; accessed 2026-09-24}
}

@misc{spdm-rs,
  author={{Confidential Computing Consortium SPDM Tools Project}},
  title={spdm-rs: A {Rust} implementation of {DMTF} {SPDM}},
  howpublished={\url{https://github.com/ccc-spdm-tools/spdm-rs}},
  note={Commit c8b574f6; accessed 2026-09-24}
}

@inproceedings{aflnet,
  author    = {Van-Thuan Pham and Marcel B{\"o}hme and Abhik Roychoudhury},
  title     = {{AFLNet}: A Greybox Fuzzer for Network Protocols},
  booktitle = {IEEE International Conference on Software Testing, Validation and Verification (ICST)},
  pages     = {460--465},
  year      = {2020}
}

@inproceedings{sgfuzz,
  author    = {Jinsheng Ba and Marcel B{\"o}hme and Zahra Mirzamomen and Abhik Roychoudhury},
  title     = {Stateful Greybox Fuzzing},
  booktitle = {31st USENIX Security Symposium},
  pages     = {3255--3272},
  year      = {2022}
}

@inproceedings{chatafl,
  author    = {Ruijie Meng and Martin Mirchev and Marcel B{\"o}hme and Abhik Roychoudhury},
  title     = {Large Language Model guided Protocol Fuzzing},
  booktitle = {Network and Distributed System Security Symposium (NDSS)},
  year      = {2024}
}

@inproceedings{kitagawa2010aspfuzz,
  title={{AspFuzz}: A state-aware protocol fuzzer based on application-layer protocols},
  author={Kitagawa, Takahisa and Hanaoka, Miyuki and Kono, Kenji},
  booktitle={The IEEE symposium on Computers and Communications},
  pages={202--208},
  year={2010},
  organization={IEEE}
}

@article{song2019spfuzz,
  title={{SPFuzz}: a hierarchical scheduling framework for stateful network protocol fuzzing},
  author={Song, Congxi and Yu, Bo and Zhou, Xu and Yang, Qiang},
  journal={{IEEE} Access},
  volume={7},
  pages={18490--18499},
  year={2019},
  publisher={IEEE}
}

@article{aflnet5,
  author  = {Ruijie Meng and Van-Thuan Pham and Marcel B{\"o}hme and Abhik Roychoudhury},
  title   = {{AFLNet} Five Years Later: On Coverage-Guided Protocol Fuzzing},
  journal = {IEEE Transactions on Software Engineering},
  volume  = {51},
  number  = {4},
  pages   = {960--974},
  year    = {2025}
}

@inproceedings{zfuzzer,
  author    = {Mengfei Ren and Xiaolei Ren and Huadong Feng and Jiang Ming and Yu Lei},
  title     = {{Z-Fuzzer}: Device-agnostic Fuzzing of {Zigbee} Protocol Implementation},
  booktitle = {14th ACM Conference on Security and Privacy in Wireless and Mobile Networks (WiSec)},
  pages     = {347--358},
  year      = {2021}
}

@inproceedings{seqfuzzer,
  author    = {Hui Zhao and Zhihui Li and Hansheng Wei and Jianqi Shi and Yanhong Huang},
  title     = {{SeqFuzzer}: An Industrial Protocol Fuzzing Framework from a Deep Learning Perspective},
  booktitle = {IEEE Conference on Software Testing, Validation and Verification (ICST)},
  pages     = {59--67},
  year      = {2019}
}

@inproceedings{deruiter-tls,
  author    = {Joeri de Ruiter and Erik Poll},
  title     = {Protocol State Fuzzing of {TLS} Implementations},
  booktitle = {24th USENIX Security Symposium},
  pages     = {193--206},
  year      = {2015}
}

@inproceedings{dtls-statefuzz,
  author    = {Paul Fiter{\u{a}}u-Bro{\c{s}}tean and Bengt Jonsson and Robert Merget and Joeri de Ruiter and Konstantinos Sagonas and Juraj Somorovsky},
  title     = {Analysis of {DTLS} Implementations Using Protocol State Fuzzing},
  booktitle = {29th USENIX Security Symposium},
  pages     = {2523--2540},
  year      = {2020}
}

@inproceedings{edhocfuzzer,
  author    = {Konstantinos Sagonas and Thanasis Typaldos},
  title     = {{EDHOC-Fuzzer}: An {EDHOC} Protocol State Fuzzer},
  booktitle = {32nd ACM SIGSOFT International Symposium on Software Testing and Analysis (ISSTA)},
  pages     = {1495--1498},
  year      = {2023}
}

@inproceedings{dyfuzzing,
  author    = {Max Ammann and Lucca Hirschi and Steve Kremer},
  title     = {{DY} Fuzzing: Formal {Dolev-Yao} Models Meet Cryptographic Protocol Fuzz Testing},
  booktitle = {IEEE Symposium on Security and Privacy (S\&P)},
  pages     = {1481--1499},
  year      = {2024}
}

@article{jayasena2025firmwall,
  title={{FirmWall}: Directed symbolic execution of firmware binaries for defending against unauthorized system calls},
  author={Jayasena, Aruna and Mishra, Prabhat},
  journal={IEEE Transactions on Information Forensics and Security},
  volume={20},
  pages={6999--7012},
  year={2025},
  publisher={IEEE}
}

@article{jayasena2024hive,
  title={{HIVE}: Scalable hardware-firmware co-verification using scenario-based decomposition and automated hint extraction},
  author={Jayasena, Aruna and Mishra, Prabhat},
  journal={IEEE Transactions on Computer-Aided Design of Integrated Circuits and Systems},
  volume={43},
  number={10},
  pages={3278--3291},
  year={2024},
  publisher={IEEE}
}

@misc{naveh2024device,
  title={Device Attestation Model in Confidential Computing Environment},
  author={{Intel Corporation}},
  howpublished={Document 351998-003, \url{https://cdrdv2.intel.com/v1/dl/getContent/742533}},
  month=feb,
  year={2023}
}

@misc{intel2023intel,
  title={{Intel{\textregistered} TDX Connect} Architecture Specification},
  author={{Intel Corporation}},
  howpublished={Document 354629-001US, \url{https://cdrdv2-public.intel.com/773614/intel-tdx-connect-architecture-specification.pdf}},
  month=mar,
  year={2023}
}

@misc{devices2023amd,
  title={{AMD SEV-TIO}: Trusted {I/O} for Secure Encrypted Virtualization},
  author={{Advanced Micro Devices}},
  howpublished={White paper, \url{https://www.amd.com/content/dam/amd/en/documents/developer/sev-tio-whitepaper.pdf}},
  month=mar,
  year={2023}
}

@article{jayasena2024directed,
  title={Directed test generation for hardware validation: A survey},
  author={Jayasena, Aruna and Mishra, Prabhat},
  journal={ACM Computing Surveys},
  volume={56},
  number={5},
  pages={1--36},
  year={2024},
  publisher={ACM, New York, NY}
}

@article{jayasena2025fuss,
  title={{FuSS}: Coverage-directed hardware fuzzing with selective symbolic execution},
  author={Jayasena, Aruna and Nallapaneni, Sai Suprabhanu and Mishra, Prabhat},
  journal={ACM Transactions on Embedded Computing Systems},
  volume={24},
  number={5s},
  pages={1--24},
  year={2025},
  publisher={ACM, New York, NY}
}

@article{witharana2024incremental,
  title={Incremental concolic testing of register-transfer level designs},
  author={Witharana, Hasini and Jayasena, Aruna and Mishra, Prabhat},
  journal={ACM Transactions on Design Automation of Electronic Systems},
  volume={29},
  number={3},
  pages={1--23},
  year={2024},
  publisher={ACM, New York, NY}
}

@inproceedings{liu2024co3,
  title={{CO3}: Concolic co-execution for firmware},
  author={Liu, Changming and Mera, Alejandro and Kirda, Engin and Xu, Meng and Lu, Long},
  booktitle={33rd USENIX Security Symposium (USENIX Security 24)},
  pages={5591--5608},
  year={2024}
}

@inproceedings{cremers2023formal,
  title={Formal analysis of {SPDM}: Security protocol and data model version 1.2},
  author={Cremers, Cas and Dax, Alexander and Naska, Aurora},
  booktitle={32nd USENIX Security Symposium (USENIX Security 23)},
  pages={6611--6628},
  year={2023}
}

@inproceedings{de2008z3,
  title={{Z3}: An efficient {SMT} solver},
  author={De Moura, Leonardo and Bj{\o}rner, Nikolaj},
  booktitle={International conference on Tools and Algorithms for the Construction and Analysis of Systems},
  pages={337--340},
  year={2008},
  organization={Springer}
}

@misc{pcisig-cma-tdisp,
  author={{PCI-SIG}},
  title={{TEE} Device Interface Security Protocol ({TDISP})},
  howpublished={PCI Express Engineering Change Notice, \url{https://pcisig.com/tee-device-interface-security-protocol-tdisp}},
  year={2022}
}

@misc{nvidia-attestation,
  author={{NVIDIA Corporation}},
  title={{NVIDIA} Attestation},
  howpublished={\url{https://docs.nvidia.com/attestation/}},
  note={Accessed 2026-11-11}
}

@article{burke2024securing,
  title={Securing cloud file systems with trusted execution},
  author={Burke, Quinn and Beugin, Yohan and Hoak, Blaine and King, Rachel and Pauley, Eric and Sheatsley, Ryan and Yu, Mingli and He, Ting and La Porta, Thomas F and McDaniel, Patrick},
  journal={IEEE Transactions on Dependable and Secure Computing},
  volume={22},
  number={3},
  pages={1976--1992},
  year={2024},
  publisher={IEEE}
}

@inproceedings{baumann2014haven,
  title={Shielding Applications from an Untrusted Cloud with {Haven}},
  author={Baumann, Andrew and Peinado, Marcus and Hunt, Galen},
  booktitle={11th USENIX Symposium on Operating Systems Design and Implementation (OSDI)},
  pages={267--283},
  year={2014}
}

@misc{amd2020sevsnp,
  title={{AMD SEV-SNP}: Strengthening {VM} Isolation with Integrity Protection and More},
  author={{Advanced Micro Devices}},
  howpublished={White paper},
  year={2020}
}

\end{document}